\documentclass[10pt,twocolumn,amsmath,amssymb,longbibliography,nofootinbib,showkeys,eprint]{revtex4-2}
\usepackage{array}[=2016-10-06]

\usepackage{graphicx}
\usepackage{bm}
\usepackage[separate-uncertainty=true]{siunitx}
\usepackage[colorlinks=true,allcolors=blue]{hyperref}

\DeclareSIUnit\ufm{fm}
\DeclareSIUnit\uMeV{MeV}
\DeclareSIUnit\uGeV{GeV}
\DeclareSIUnit\ueV{eV}
\DeclareSIUnit\umeV{meV}
\DeclareSIUnit\uPa{Pa}

\newcommand{\BD}{\mathrm{BD}}
\newcommand{\rch}{r_{\mathrm{ch}}}
\newcommand{\rt}{\tilde r}

\newcommand{\figorbox}[3]{%
  \IfFileExists{#1}{\includegraphics[width=#2]{#1}}{%
  \fbox{\parbox[c][#3][c]{#2}{\centering\small Figure file \texttt{\detokenize{#1}} not found\\
  (this figure was not embedded in the source .docx file).}}}}

\begin{document}

\title{A Scalar--Tensor Model of the Nucleon:\\ Quark Binding Mediated by a Brans--Dicke Field}

\author{Yousef Sobouti}
\affiliation{Institute for Advanced Studies in Basic Sciences (IASBS), Zanjan, Iran}
\affiliation{Iran Academy of Sciences, Iran}

\author{Sadollah Nasiri Gheydari}
\affiliation{Institute for Advanced Studies in Basic Sciences (IASBS), Zanjan, Iran}

\begin{abstract}
We explore a model of the nucleon in which three massive Dirac spinors are bound by the tensor field of general relativity together with a Brans--Dicke scalar $\phi$ that is short-ranged ($m_\phi c^2\approx\qty{2}{\uGeV}$) and strongly coupled ($\beta\approx10^{40}$) to the trace of their stress--energy tensor. Inside a hadron the interaction is about $10^{39}$ times stronger than Newtonian gravity; beyond a few femtometers it reduces to ordinary gravity. With the charge radius fixed at \qty{0.84}{\ufm}, the self-consistent solution is a stable, bag-like nucleon: the quarks are nearly free in the core and held by a force that peaks at \qty{1.1}{\uGeV\per\ufm}, close to the QCD string tension, though a quark can escape with about \qty{280}{\uMeV}. The mass, \qty{1.46}{\uGeV}, is as high as in the bare MIT bag model; a self-consistent pion cloud lowers it to \qty{1.28}{\uGeV}, 18\% above the spin-averaged $N$--$\Delta$ mass, and, with the SU(6) factor, the axial charge is $g_A=1.27$ (measured: 1.275). If the scalar also couples to leptons, as a universal gravitational coupling would require, a rough estimate gives a shift of about \qty{0.7}{\ueV} in the $2S$ level of muonic hydrogen, well beyond the experimental uncertainty. Reconciling the model with this measurement is its main open question, and also its most direct test.
\end{abstract}

\maketitle

%% ====================================================================
\section{Introduction}\label{sec:intro}

Quarks are massive spin-$\tfrac12$ particles. Two facts about them are widely accepted: (1) a strong binding force of femtometer range confines them within hadrons, and (2) far from a hadron, its gravity is the ordinary Newtonian or general-relativistic (GR) one. We ask whether a single scalar--tensor theory can account for both: whether a Brans--Dicke-type scalar field, combined with the tensor field of GR, can bind three quarks into a nucleon with realistic radius and mass while leaving gravity unchanged at large distances. We call this combination a ``gravostrong'' interaction. The name reflects a structural parallel with the electroweak interaction. There the massless photon carries a long-range force and the massive $W$ and $Z$ a short-range one; here the massless tensor field of general relativity carries long-range gravity and a massive, strongly coupled Brans--Dicke scalar a short-range force strong enough to bind quarks. The parallel is in structure only: the carriers have spin 2 and spin 0 rather than both spin 1, and the short range comes from the scalar's mass, not from a broken gauge symmetry.

A short-range ``strong gravity'' for hadrons goes back to Isham, Salam and Strathdee~\cite{Isham71}, who added to GR a massive spin-2 field identified with the $f(1270)$ meson, coupled to hadrons with a strength of order $1/\mathrm{GeV}^2$; the program was extended to strong-gravity solitons~\cite{Sivaram79}. A massive spin-2 field, however, generically carries a ghost~\cite{Boulware72}. Our second field is instead the scalar of Brans and Dicke~\cite{BransDicke61} (BD), who, following Jordan~\cite{Jordan55}, made the gravitational coupling a dynamical field, $G_{\rm eff}=G/\phi$. It is ghost-free for $\omega_{\BD}>-3/2$, and its coupling and range are free parameters: a strong coupling provides fact (1), and a short range fact (2), since beyond a few femtometers the scalar dies away and GR is recovered.

This paper belongs to a broader program of removing point-particle singularities by letting the wave function of a particle, rather than a point, act as the source of its field: for the electron's charge and magnetic moment~\cite{Sobouti22} and for point masses in general relativity~\cite{SobSheik25}. Here a quark is likewise not treated as a point: it is replaced by a Dirac spinor wave, an extended field, and the binding scalar is sourced by the stress--energy of these bound-state wave functions. This departs from the point-like constituents seen in deep inelastic scattering, and the fast fall of the model's $A(t)$ (Sec.~\ref{sec:gff}) is one of its consequences.

The proton's gravitational form factors, the matrix elements of its energy--momentum tensor $T^{\mu\nu}$, have in recent years been extracted from experiment without any gravitational probe (for a review see Ref.~\cite{Polyakov18}), though with model-dependent analyses~\cite{Kumericki19}: deeply virtual Compton scattering (DVCS) gives the quark part and the pressure distribution~\cite{Burkert18}, and threshold $J/\psi$ photoproduction the gluonic mass and scalar radii (J/$\psi$-007~\cite{Duran23}). In our model the trace of $T^{\mu\nu}$ is also the source of the binding scalar, so these form factors probe the binding field itself.

\paragraph{Relation to the QCD picture of the nucleon.} The model is not offered as a replacement for QCD; Secs.~\ref{sec:gff} and~\ref{sec:conclusions} and Tables~\ref{tab:qcd} and~\ref{tab:discrepancies} set out where it agrees with it and where it differs. In the strong-coupling limit it is a soliton bag of the Friedberg--Lee type; what is new is the identification of the bag scalar with the Brans--Dicke field, not the dynamics.

%% ====================================================================
\section{Field equations}\label{sec:field}

The model has three fields: the metric $g_{\mu\nu}$, the tensor field of general relativity; a Brans--Dicke scalar $\phi$ with a potential $V(\phi)$~\cite{BransDicke61}; and a Dirac field $\psi$ for the quarks. The Dirac field couples minimally to the metric and not directly to $\phi$~\cite{BrillWheeler57,Alcubierre25}. The action is
\begin{multline}
S=\frac{\hbar c}{16\pi\ell_P^2}\int d^4x\sqrt{-g}\Big[\phi R-\frac{\omega_{\BD}}{\phi}\,\partial_\mu\phi\,\partial^\mu\phi\\
-V(\phi)\Big]+S_{\rm Dirac}[g,\psi],
\end{multline}
where the Dirac action is
\begin{equation}
S_{\rm Dirac}[g,\psi]=\int d^4x\,\sqrt{-g}\;\bar\psi\big(i\hbar c\,\gamma^\mu D_\mu-mc^2\big)\psi .
\end{equation}
Here $m$ is the quark mass, $\gamma^\mu=e^\mu{}_a\gamma^a$ are the Dirac matrices carried into curved spacetime by a tetrad $e^\mu{}_a$, and $D_\mu$ is the spinor covariant derivative. The Planck length is $\ell_P=(G_N\hbar/c^3)^{1/2}\approx\qty{1.616e-35}{m}=\qty{1.616e-20}{\ufm}$. Varying $g^{\mu\nu}$ and $\phi$ gives, with $\kappa_g=8\pi\ell_P^2/\hbar c$,
\begin{multline}
G_{\mu\nu}=\frac{\kappa_g}{\phi}T_{\mu\nu}+\frac{\omega_{\BD}}{\phi^2}\Big(\partial_\mu\phi\,\partial_\nu\phi-\tfrac12 g_{\mu\nu}(\partial\phi)^2\Big)\\
+\frac{1}{\phi}\big(\nabla_\mu\nabla_\nu\phi-g_{\mu\nu}\Box\phi\big)-g_{\mu\nu}\frac{V}{2\phi},
\end{multline}
\begin{equation}
\Box\phi=\beta\big(\kappa_g T+\phi V'(\phi)-2V(\phi)\big),\qquad \beta\equiv\frac{1}{2\omega_{\BD}+3}.
\end{equation}
For the static, spherical metric
\begin{equation}
ds^2=-\alpha^2c^2dt^2+a^2dr^2+r^2d\Omega^2
\end{equation}
these become two first-order equations for $\alpha$ and $a$ and a second-order equation for $\phi$:
\begin{multline}
\frac{\alpha'}{\alpha}=\frac{r}{2\phi+r\phi'}\Big[\frac{\phi(a^2-1)}{r^2}-\frac{2\phi'}{r}+\Big(\frac{1}{2\beta}-\frac32\Big)\frac{\phi'^2}{2\phi}\\
+\kappa_g a^2 p_r-\frac{a^2V}{2}\Big],
\end{multline}
\begin{multline}
\frac{a'}{a}=-\frac{r}{2\phi}\Big[\frac{\phi(a^2-1)}{r^2}+\frac{\alpha'}{\alpha}\phi'-\Big(\frac{1}{2\beta}-\frac32\Big)\frac{\phi'^2}{2\phi}-\kappa_g a^2c^2\rho\\
-a^2\beta\big(\kappa_g T+\phi V'-2V\big)-\frac{a^2V}{2}\Big],
\end{multline}
\begin{equation}
\phi''+\Big(\frac{\alpha'}{\alpha}-\frac{a'}{a}+\frac{2}{r}\Big)\phi'=a^2\beta\big(\kappa_g T+\phi V'-2V\big).
\end{equation}
The scalar equation follows from varying $\phi$ and eliminating $R$ with the trace of the field equations~\cite{BransDicke61}. The two first-order equations come from the $rr$ component of the metric equation, solved for $\alpha'/\alpha$, and from the $tt$ component, solved for $a'/a$ after $\phi''$ is eliminated with the scalar equation. Here $\rho$ and $p_r$ are the energy density and radial pressure of the quarks, given below.

Varying $\bar\psi$ gives the Dirac equation
\begin{equation}
\big(i\gamma^\mu D_\mu-\kappa\big)\psi=0,\quad D_\mu=\partial_\mu+\tfrac14\,\omega_{\mu ab}\gamma^a\gamma^b,\quad \kappa=\frac{mc}{\hbar},
\end{equation}
where $\omega_{\mu ab}$ is the spin connection of the tetrad~\cite{BrillWheeler57,Alcubierre25}. For the ground state we take
\begin{equation}
\psi\propto\big(f\,T_1,\; i f\,T_2,\; i g\,T_1,\; g\,T_2\big)\,e^{-i\omega t},
\end{equation}
\begin{equation}
T_1=\frac{\cos(\theta/2)}{\sqrt{4\pi}}\,e^{i\varphi/2},\qquad T_2=\frac{\sin(\theta/2)}{\sqrt{4\pi}}\,e^{i\varphi/2}.
\end{equation}
Here $f(r)$ and $g(r)$ are the radial amplitudes of the upper and lower components, and $T_1$, $T_2$ are the $j=\tfrac12$, $m=\tfrac12$ angular functions in the spherical tetrad. Since $|T_1|^2+|T_2|^2=1/4\pi$, the density $\psi^\dagger\psi$ and the diagonal stresses are spherically symmetric, and the angles drop out of the field equations. With $K=\omega/c$ and $\kappa=mc/\hbar$, the radial equations are
\begin{align}
f'&=-f\Big(\frac{\alpha'}{2\alpha}+\frac{1-a}{r}\Big)-a\Big(\frac{K}{\alpha}+\kappa\Big)g,\\
g'&=-g\Big(\frac{\alpha'}{2\alpha}+\frac{1+a}{r}\Big)+a\Big(\frac{K}{\alpha}-\kappa\Big)f.
\end{align}
The nonzero components of the Dirac stress--energy tensor (the symmetric Belinfante tensor, evaluated on shell) are
\begin{align}
c^2\rho&=\frac{\hbar c\,K}{4\pi\alpha}(f^2+g^2),\\
p_r&=\frac{\hbar c}{4\pi}\Big[\frac{K}{\alpha}(f^2+g^2)-\kappa(f^2-g^2)-\frac{2fg}{r}\Big],\\
p_t&=\frac{\hbar c}{4\pi}\,\frac{fg}{r}.
\end{align}
Its trace on shell is
\begin{equation}
T=-c^2\rho+p_r+2p_t=-\frac{\hbar c\,\kappa}{4\pi}(f^2-g^2)\propto\bar\psi\psi .
\end{equation}
The normalization is $\int a\,r^2(f^2+g^2)\,dr=1$.

%% ====================================================================
\section{Strongly coupled, short-range limit}\label{sec:limit}

Strong Brans--Dicke binding inside and weak general relativity outside follow from a large $\beta$ and a massive scalar. We take $V=m_\phi^2(\phi-1)^2/(2\beta)$, so $\phi\to1$ at infinity (as in massive Brans--Dicke theory~\cite{Perivolaropoulos10}), and take $\beta$ large ($\beta\approx10^{40}$, i.e.\ $\omega_{\BD}$ just above $-3/2$ to avoid a ghost) while keeping $\beta\ell_P^2$ and $m_\phi$ fixed. These two quantities set the scalar's coupling and its range. The large number is put in, not derived: $\beta\approx10^{40}$ means $2\omega_{\BD}+3\approx10^{-40}$, a fine-tuning next to the singular point $\omega_{\BD}=-3/2$, where the scalar has no dynamics, and nothing in the model protects it against quantum corrections. The hierarchy between gravity and the strong force is thereby restated, not explained.

With the proposed potential, $\phi V'-2V=(m_\phi^2/\beta)(\phi-1)$. So the scalar equation becomes
\begin{multline}
\frac{1}{a^2}\Big[\phi''+\Big(\frac{\alpha'}{\alpha}-\frac{a'}{a}+\frac2r\Big)\phi'\Big]-m_\phi^2(\phi-1)\\
=\frac{8\pi\beta\ell_P^2}{\hbar c}\,T .
\end{multline}
The scalar is sourced by the trace of the Dirac stress tensor with strength $8\pi\beta\ell_P^2/\hbar c=\beta\kappa_g\approx\qty{0.40}{\ufm\per\uMeV}$ (for $\beta=1.2\times10^{40}$), and it is screened beyond a range $1/m_\phi$. Outside a hadron $T=0$ and $(\phi-1)$ falls off as $e^{-m_\phi r}/r$ to 1 within a few femtometers.

The metric equations behave differently. Once $\Box\phi$ is replaced by the expression above, $\beta$ survives only in the direct coupling $\kappa_g T/\phi$, which carries $\ell_P^2$ alone, and in the bare potential $V/(2\phi)$. Both are smaller than the scalar terms by $1/\beta\approx10^{-40}$ and are dropped. Inside a hadron the metric is therefore shaped by the scalar alone; outside, where $\phi=1$, the equations reduce to those of general relativity.

In the Einstein frame the scalar's kinetic coefficient is $(2\omega_{\BD}+3)/2=1/(2\beta)$: small but positive, so there is no ghost, and after canonical normalization the scalar's coupling to matter grows as $\sqrt\beta$.

\paragraph{Why $\phi$ rises rather than falls.} A fall of $\phi$ inside a hadron, which would raise $G_{\rm eff}=G/\phi$, is excluded: for $\beta>0$ matter raises $\phi$. The quarks are bound instead by the fall of their effective mass, $m/\sqrt\phi$ (Sec.~\ref{sec:results}).

\paragraph{Conformal flatness.} In the Einstein frame, $\tilde g=\phi\,g$, the scalar's energy and the matter coupling both carry a factor $1/\beta$, so $\tilde g$ is flat to $10^{-40}$. The Jordan metric that matter feels is therefore
\begin{equation}
ds^2=\phi^{-1}\big(-c^2dt^2+d\rt^2+\rt^2d\Omega^2\big),
\end{equation}
\begin{equation}
\alpha=\phi^{-1/2},\quad r=\rt\,\phi^{-1/2},\quad a=\Big(1-\frac{\rt\,\phi_{,\rt}}{2\phi}\Big)^{-1},
\end{equation}
where $d\tilde s^2=-c^2dt^2+d\rt^2+\rt^2d\Omega^2$ is flat. Primes denote $d/d\rt$. So $\alpha$ and $a$ are not new assumptions: in this limit both are fixed by the single function $\phi$, and $\rt$ is the radial coordinate in which space looks flat.

The Dirac equation is conformally covariant apart from its mass term, so in flat coordinates the quark has a position-dependent mass $m/\sqrt\phi$. With $u=\ln\phi$ and units $\hbar=c=mc/\hbar=1$, the whole system reduces to
\begin{align}
f'&=-(K+e^{-u/2})\,g,\label{eq:red1}\\
g'&=-\frac{2g}{\rt}+(K-e^{-u/2})\,f,\label{eq:red2}\\
u''+\frac{2u'}{\rt}&=-2\beta\ell_P^2e^{-u/2}(f^2-g^2)+m_\phi^2(1-e^{-u})e^{-u},\label{eq:red3}
\end{align}
with $\int\rt^2(f^2+g^2)\,d\rt=1$. This is a Dirac fermion bound by its own scalar field, the same structure as the soliton bag model of Friedberg and Lee~\cite{FL77a,FL77b} (see also Ref.~\cite{Goldflam82}) and its later forms (reviewed in Refs.~\cite{Birse90,LeePang92}), here written in geometric form.

\paragraph{Weak-field limit.} For large $r$, $G_{\rm eff}(r)=G\big[1+\beta e^{-r/\lambda_\phi}\big]$ with $\lambda_\phi=\hbar/(m_\phi c)$. With $\beta\approx10^{40}$ the scalar force dominates within about \qty{1}{\ufm} and is exponentially negligible at macroscopic distances, so Solar-System tests ($\gamma_{\rm PPN}\to1$) are unaffected; the Cassini bound is $|\gamma_{\rm PPN}-1|\lesssim2\times10^{-5}$~\cite{Bertotti03}.

%% ====================================================================
\section{Numerical method and checks}\label{sec:numerics}

We solve the reduced system as a two-point boundary-value problem with $K=\omega/c$ (that is, $\hbar\omega/mc^2$ in the reduced units) as an unknown eigenvalue (collocation, \texttt{scipy} \texttt{solve\_bvp}, tolerance $10^{-7}$ to $10^{-8}$).

\paragraph{Units and the physical scale.} The equations are solved with $\hbar=c=m=1$; the only inputs are $m_\phi/m$ and $\beta\ell_P^2(mc/\hbar)^2$. Each solution gives its charge radius as a pure number, $2.98\,\hbar/(mc)$ for the solution of Sec.~\ref{sec:results}, so setting $\rch=\qty{0.84}{\ufm}$ fixes $m\approx\qty{699}{\uMeV}$ and with it every other mass and length ($m_\phi\approx\qty{1958}{\uMeV}$; $\rt_{\max}=40$ is about \qty{11}{\ufm}). The product $M\rch\approx6.2\,\hbar c$ is a prediction however the scale is set. We fix it by the radius rather than the mass because the mass still lacks known corrections (Sec.~\ref{sec:discussion}), because a spin-blind scalar should be compared with the spin-averaged \qty{1085}{\uMeV} rather than \qty{938}{\uMeV}, and because the structural results are the main comparisons; fixing $M=\qty{1085}{\uMeV}$ instead would give $m\approx\qty{520}{\uMeV}$ and $\rch\approx\qty{1.13}{\ufm}$.

\paragraph{Frame in which radii are defined.} All radii, densities and Fourier transforms in this paper are taken in the flat Einstein-frame coordinate $\rt$, with $d^3\rt=4\pi\rt^2\,d\rt$. The Jordan-frame volume element is $\sqrt{-g}\,d^3x=\alpha\,a\,r^2\,dr\,d\Omega=\phi^{-2}\rt^2\,d\rt\,d\Omega$, and the factor $\phi^{-2}$ is absorbed by the conformal rescaling of the Dirac field, $\psi=\phi^{3/4}\tilde\psi$ (the lapse $\alpha$ is part of $\sqrt{-g}\,j^t$), so the charge, the energy and the von Laue integral take the flat form $\int\rt^2(\cdots)\,d\rt$. Since Maxwell's equations are conformally invariant, electron scattering sees the flat-frame charge distribution: $\rch^2=\langle\rt^2\rangle=\int\rt^4(f^2+g^2)\,d\rt$ and
\begin{equation}
G_E(q)=\int d^3\rt\;e^{i\mathbf q\cdot\tilde{\mathbf r}}\,\rho_{\rm ch}(\rt),\qquad \rch^2=-6\,\frac{dG_E}{dQ^2}\Big|_{Q^2=0},
\end{equation}
with $Q^2=q^2$; the gravitational form factors of Sec.~\ref{sec:gff} are defined in the same way. The radius is nevertheless frame dependent: Table~\ref{tab:frames} gives the rms radius of the same charge distribution measured with the Jordan areal radius $r=\rt\,\phi^{-1/2}$ and with the proper radial distance $\ell=\int\phi^{-1/2}d\rt$, with $\rch=\qty{0.84}{\ufm}$ in $\rt$.

\begin{table}[t]
\caption{Root-mean-square radius of the quark charge distribution of Sec.~\ref{sec:results}, $\sqrt{\langle x^2\rangle}$, for different choices of the radial variable $x$ (same distribution $\rt^2(f^2+g^2)$, scale fixed by $\rch=\qty{0.84}{\ufm}$ in $\rt$).}\label{tab:frames}
\begin{ruledtabular}
\begin{tabular}{ll}
Radial variable $x$ & rms radius\\
\hline
Flat coordinate $\rt$ (used here) & \qty{0.84}{\ufm}\\
Jordan areal radius $r=\rt\,\phi^{-1/2}$ & \qty{0.54}{\ufm}\\
Jordan proper radial distance $\ell$ & \qty{0.21}{\ufm}\\
\end{tabular}
\end{ruledtabular}
\end{table}

\paragraph{Boundary conditions.} The unknowns are $f$, $g$, $u$, $u'$ and the norm $N(\rt)=\int_0^{\rt}\rt'^2(f^2+g^2)\,d\rt'$, together with the eigenvalue $K$.
\begin{itemize}
\item \textbf{Inner boundary} ($\rt_0=10^{-4}$): $g=(K-e^{-u/2})\,f\,\rt/3$, $u'=0$, $N=0$.
\item \textbf{Outer boundary} ($\rt_{\max}=40$, about \qty{11}{\ufm}): $N=1$; $g=s\,f/(1+K)$ with $s=\sqrt{1-K^2}$ for the decaying spinor; $u'=-(m_\phi+1/\rt_{\max})\,u$ for the Yukawa tail.
\item \textbf{Continuation:} in $\beta\ell_P^2$ from strong to weak coupling; the ground state is checked to be nodeless with $K<1$.
\end{itemize}
Checks:
\begin{itemize}
\item Inserting $\alpha=\phi^{-1/2}$ and $a(r)$ into the full Jordan-frame equations of Sec.~\ref{sec:field} ($\beta\to\infty$) gives residuals below $4\times10^{-6}$, against terms of order 0.3--0.5.
\item In the pure Einstein--Dirac limit the solver reproduces the known Einstein--Dirac behavior: a minimum of $\omega/m$ near 0.73 and a minimum size of about $1.3\,\hbar/(mc)$.
\end{itemize}

%% ====================================================================
\section{Results: a three-quark model nucleon}\label{sec:results}

Three quarks in a common orbital give a bound, mechanically stable nucleon with charge radius \qty{0.84}{\ufm}, $D(0)=-1.18$ and a pressure that turns from repulsive to binding at \qty{0.72}{\ufm}. Its mass, \qty{1.46}{\uGeV}, is about 35\% above the spin-averaged nucleon--$\Delta$ mass. A pion cloud, added in Sec.~\ref{sec:pion}, lowers it to \qty{1.28}{\uGeV}.

\paragraph{Setup.} The three quarks occupy the $1s_{1/2}$ orbital; color antisymmetry makes this allowed (color is only a passive label that carries the antisymmetry; the model has no color dynamics, and the SU(6) factors used below are taken from the quark model). In the mean-field approximation each quark moves in the scalar field sourced by all three, so the source term of Sec.~\ref{sec:limit} is multiplied by 3 at fixed single-quark coupling. The mass is $M=(E^2-3\langle p^2\rangle)^{1/2}$, with $E=3\hbar\omega+E_{\rm field}$ and the spurious center-of-mass motion removed. The solution shown has $V=m_\phi^2(\phi-1)^2/(2\beta)$, $m_\phi/m=2.8$ and $\beta\ell_P^2=40\,(\hbar/mc)^2$, the strongest coupling at which the solver converged fully.

\begin{figure*}[t]
\centering
\includegraphics[width=0.46\textwidth]{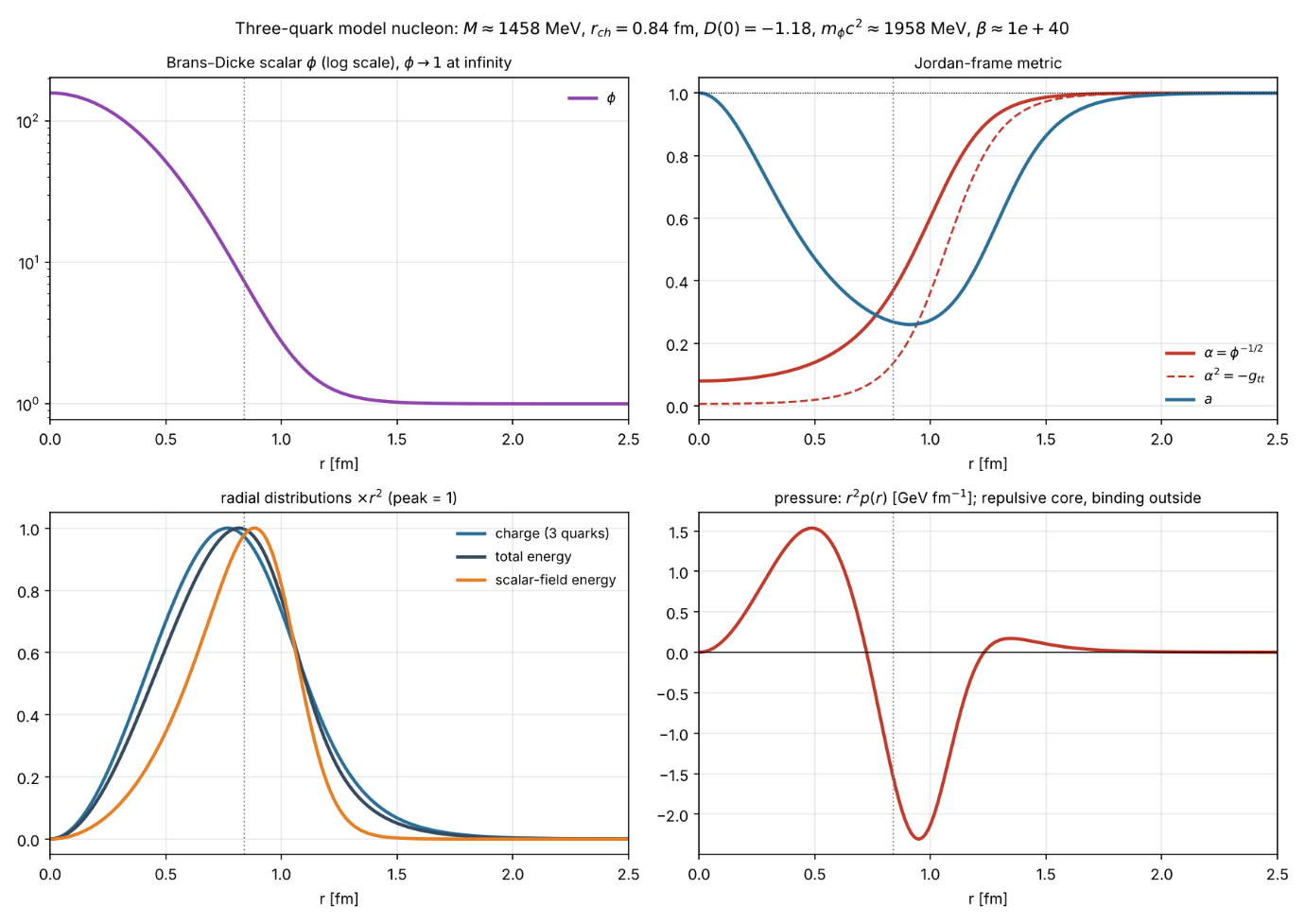}
\caption{The three-quark nucleon ($\beta\ell_P^2=40\,(\hbar/mc)^2$, $m_\phi/m=2.8$). Top: the scalar $\phi$ and the metric functions $\alpha$ and $a$. Bottom: charge, energy and scalar-field-energy densities ($\times r^2$) and the pressure $r^2p(r)$, against the Einstein-frame radius $\rt$ (Sec.~\ref{sec:gff}). Dotted line: charge radius \qty{0.84}{\ufm}.}\label{fig:nucleon}
\end{figure*}

\begin{table*}[t]
\caption{Nucleon properties: the model compared with experiment and lattice QCD. The Model column is the solution with $m_\phi/m=2.8$ and $\beta\ell_P^2=40\,(\hbar/mc)^2$.}\label{tab:props}
\begin{ruledtabular}
\begin{tabular}{lcr}
Quantity & Model & Experiment / lattice\\
\hline
Charge radius & \qty{0.84}{\ufm} (input) & \qty{0.84}{\ufm}\\
Mass radius, J/$\psi$-007 definition & \qty{0.84}{\ufm} & \qty{0.755}{\ufm} (holographic) $\cdot$ \qty{0.472}{\ufm} (GPD)\\
Scalar radius, J/$\psi$-007 definition & \qty{0.87}{\ufm} & \qty{1.069}{\ufm} (holographic) $\cdot$ \qty{0.695}{\ufm} (GPD)\\
$D(0)$ & $-1.18$ (two formulas agree to 0.2\%); $-2.25$ with the pion cloud (Sec.~\ref{sec:pion}) & total $-3.35\pm0.58$ (lattice); gluon part $-1.8$ (holographic), $-1.9$ (lattice)\\
Pressure: central value, sign change & \qty{1.4e34}{\uPa}, \qty{0.72}{\ufm} & $\approx\qty{e35}{\uPa}$, $\approx\qty{0.6}{\ufm}$ (DVCS)\\
Mass & \qty{1458}{\uMeV} (\qty{1615}{\uMeV} before c.m.\ correction); \qty{1280}{\uMeV} with the pion cloud (Sec.~\ref{sec:pion}) & \qty{938}{\uMeV} ($N$); \qty{1085}{\uMeV} (spin-averaged $N$--$\Delta$)\\
Axial charge $g_A$ & 1.27 (from the quark profile, no fit) & 1.275 (neutron $\beta$ decay)\\
\end{tabular}
\end{ruledtabular}
\end{table*}

With $\beta=1.2\times10^{40}$ and $\hbar\omega=\qty{422}{\uMeV}$, a bag forms by itself: $\phi$ rises to 158 at the centre, so the quarks are light inside ($m/\sqrt\phi=\qty{56}{\uMeV}$) and heavy outside, separated by a wall near \qty{1}{\ufm} where $a$ has its minimum, 0.26 at \qty{0.91}{\ufm}, and $\phi$ its steepest slope. The scalar's energy sits in that wall, so its radius equals the charge radius.

\paragraph{Binding and quasi-free motion.} The scalar acts on a quark through its effective mass $m/\sqrt\phi$, so the force is $F(r)=-d(m/\sqrt\phi)c^2/dr$. Since $m/\sqrt\phi=m\alpha$, this is $F=-mc^2\,d\alpha/dr$, the gradient of the lapse: a quark at rest has energy $mc^2\alpha$, so it sits in a gravitational well whose floor, at the centre, is flat and whose wall near \qty{1}{\ufm} is steep. Near the centre it is almost zero (\qty{0.09}{\uGeV\per\ufm} at \qty{0.3}{\ufm}), so the quarks move almost freely. It rises to a maximum of \qty{1.1}{\uGeV\per\ufm} at $r\approx\qty{1.0}{\ufm}$, staying above half that value between 0.73 and \qty{1.22}{\ufm}, and vanishes again beyond \qty{2}{\ufm}. The peak is close to the QCD string tension, about \qty{0.9}{\uGeV\per\ufm}.

This is the qualitative pattern of asymptotic freedom and confinement, with two limits. The model has no running coupling: the weak force at small $r$ comes from the slow variation of $m/\sqrt\phi$ near the centre, not from a coupling that decreases at short distance. And confinement is not absolute: a quark needs $m-\hbar\omega\approx\qty{280}{\uMeV}$ to escape, whereas in QCD a pulled-out quark creates a new quark--antiquark pair instead. The model therefore predicts free particles of mass \qty{699}{\uMeV} and fractional charge above this threshold; none has been observed, so this is a conflict with experiment and not only a limit of the approximation.

\paragraph{Where the quarks are.} The radial probability $\rt^2(f^2+g^2)$ peaks at \qty{0.77}{\ufm}, just inside the charge radius: the quarks sit mostly in a shell pressed against the wall. In the Jordan frame the interior is strongly curved ($R\approx-1.2\times10^4\,\mathrm{fm}^{-2}$ at the centre, no horizon), but the curvature acts on the quarks only through $m/\sqrt\phi$, so in the Einstein frame the solution is a bag with a smooth wall between 0.6 and \qty{1.3}{\ufm} (Appendix~\ref{sec:geometry}).

\paragraph{Why the mass is high.} The product $M\rch\approx6.2\,\hbar c$ is that of the bare MIT bag~\cite{Chodos74} (about $6.0\,\hbar c$) and is fixed once $\rch$ is, so no rescaling of the parameters removes the excess. The bag reaches \qty{938}{\uMeV} only after the zero-point energy, the color-magnetic interaction and the pion cloud, none of which is in this solution; the pion cloud (Sec.~\ref{sec:pion}) removes about half of the excess. The scalar is spin-blind, so the target is the spin-averaged \qty{1085}{\uMeV}.

%% ====================================================================
\section{Mass decomposition: comparison with Ji's decomposition and lattice QCD}\label{sec:mass}

At the radius fit the model's mass is dominated by the quark mass term, the reverse of QCD; at stronger coupling the budget moves steadily towards the lattice-QCD pattern.

\begin{figure}[t]
\centering
\includegraphics[width=\columnwidth]{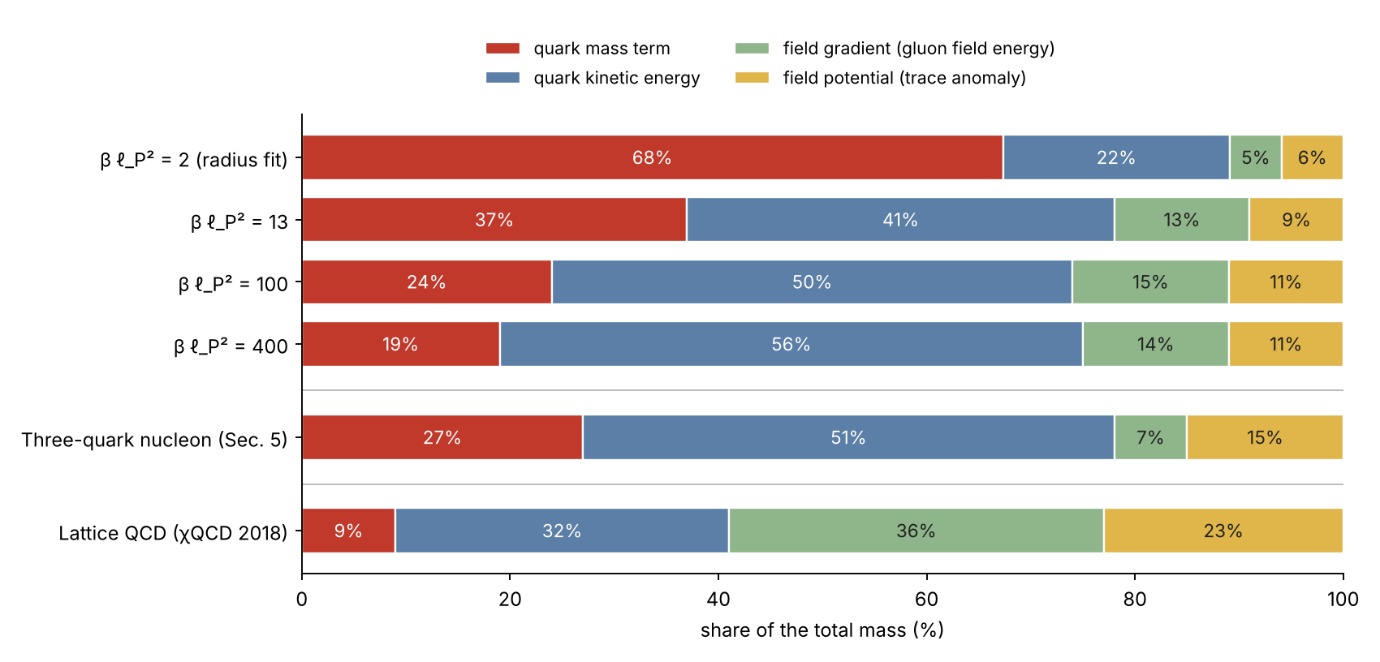}
\caption{Mass decomposition of the nucleon: the model's self-consistent solutions, each fitted to the \qty{0.84}{\ufm} charge radius, and the three-quark nucleon of Sec.~\ref{sec:results}, against lattice QCD (Yang \textit{et al.}~\cite{Yang18}). Shares by Ji-type term: quark mass term, quark kinetic energy, field gradient (counterpart of the gluon field energy) and field potential (counterpart of the trace anomaly).}\label{fig:massdec}
\end{figure}

Xiangdong Ji's decomposition~\cite{Ji95} splits the rest-frame Hamiltonian into quark energy, quark mass, gluon field energy and trace anomaly; the trace part carries exactly $M/4$. In the model the corresponding terms are
\begin{equation}
M=\sum_i\hbar\omega_i+E_{\rm field},
\end{equation}
\begin{equation}
\hbar\omega_i=\underbrace{\langle (m/\sqrt{\phi})\,\bar\psi\psi\rangle}_{\text{mass term}}+\underbrace{\langle\boldsymbol{\alpha}\cdot\mathbf{p}\rangle}_{\text{kinetic}},
\end{equation}
\begin{equation}
E_{\rm field}=\int\frac{d^3\rt}{32\pi\beta\ell_P^2}\Big[(\nabla u)^2+m_\phi^2(1-e^{-u})^2\Big].
\end{equation}
The gradient energy plays the role of the gluon field energy and the potential energy that of the anomaly; $m_\phi$ is not added to $M$ and enters only through the potential. Figure~\ref{fig:massdec} sets the model's budget against the lattice-QCD decomposition.

The trend has a simple cause. The inner quark mass $m/\sqrt{\phi(0)}$ falls from \qty{448}{\uMeV} at $\beta\ell_P^2=2$ to \qty{40}{\uMeV} at $\beta\ell_P^2=400$ (solutions beyond $\beta\ell_P^2=40$ are not yet fully converged), while the quark momentum stays fixed by confinement, $\sqrt{\langle p^2\rangle}\,c\approx375$--$\qty{430}{\uMeV}$, the lowest massless Dirac mode of a cavity of radius $R$, $k=2.04/R$ (MIT bag).

Two gaps remain. The field share reaches about 25\%, against 59\% in QCD; and at strong coupling the field-energy radius exceeds the charge radius, whereas J/$\psi$-007 finds it smaller. QCD's shares are also scheme- and scale-dependent, so only the pattern is comparable.

%% ====================================================================
\section{Gravitational form factors: model versus QCD}\label{sec:gff}

The model and QCD define gravitational form factors from the same object, the matrix element of the energy--momentum tensor; they differ in what $T^{\mu\nu}$ contains and in the role gravity plays.
\begin{multline}
\langle p'|T^{\mu\nu}_a|p\rangle=\bar u(p')\Big[A_a(t)\frac{P^\mu P^\nu}{M}+J_a(t)\frac{iP^{\{\mu}\sigma^{\nu\}\rho}\Delta_\rho}{2M}\\
+D_a(t)\frac{\Delta^\mu\Delta^\nu-g^{\mu\nu}\Delta^2}{4M}+M\bar c_a(t)g^{\mu\nu}\Big]u(p).
\end{multline}
Here $P=(p+p')/2$, $\Delta=p'-p$, and $t=\Delta^2$ is the squared momentum transfer, not time. In the rest (Breit) frame $\Delta^0=0$ and $t=-|\boldsymbol\Delta|^2$, so each form factor is a Fourier transform of a static radial distribution, with $q=\sqrt{-t}$ conjugate to $r$, where here and below $r$ is the flat coordinate $\rt$ (Sec.~\ref{sec:numerics}). For example, the energy density gives
\begin{multline}
M\Big[A(t)-\frac{t}{4M^2}\big(A(t)-2J(t)+D(t)\big)\Big]\\
=4\pi\!\int_0^\infty r^2\,\frac{\sin qr}{qr}\,\varepsilon(r)\,dr .
\end{multline}

\begin{table*}[t]
\caption{Gravitational form factors in QCD and in this model.}\label{tab:qcd}
\begin{ruledtabular}
\footnotesize
\begin{tabular}{>{\raggedright\arraybackslash}p{0.22\textwidth}>{\raggedright\arraybackslash}p{0.34\textwidth}>{\raggedright\arraybackslash}p{0.37\textwidth}}
Quantity & QCD & This model\\
\hline
Constituents of $T^{\mu\nu}$ & quarks, gluons & Dirac quarks, scalar field $\phi$ (the tensor part is suppressed by $1/\beta$)\\
Role of gravity & a name only: measured with photons and J/$\psi$; gravity plays no role in the binding & the binding itself inside a hadron (the trace of $T^{\mu\nu}$ sources $\phi$); ordinary GR outside\\
$A(0)=1$, $J(0)=\tfrac12$ & exact (Poincar\'e invariance) & exact for the total $T^{\mu\nu}$\\
$D(0)$ & not fixed by symmetry; quark part from DVCS, gluon part from threshold J/$\psi$; negative & computed from $p(r)$ and $s(r)$; negative\\
$\bar c_a(t)$ & force between quarks and gluons; sums to zero & force between quarks and scalar; sums to zero\\
Trace (scalar form factor) & $(\beta(g)/2g)F^2+(1+\gamma_m)\,m\bar\psi\psi$ & $(m/\sqrt\phi)\bar\psi\psi$ + scalar trace from gradient and potential\\
\end{tabular}
\end{ruledtabular}
\end{table*}

\paragraph{Similarities and differences.} For any spin-$\tfrac12$ particle with a conserved, symmetric $T^{\mu\nu}$ only $A(t)$, $J(t)$ and $D(t)$ are allowed, so the model's total form factors have the same meaning and normalizations as QCD's, with the scalar in the place of the gluons and $\bar c_Q=-\bar c_\phi$ just as $\bar c_q=-\bar c_g$. The static scalar carries no spin, so all of $J=\tfrac12$ comes from the quarks, whereas in QCD the gluons carry about half; $B(t)$ is not computed, and the static limit is reliable only for $-t\lesssim M^2$.

The static (large-$M$) limit links each form factor to a radial distribution. The energy density, the isotropic pressure $p=(p_r+2p_t)/3$ and the shear $s=p_r-p_t$ give
\begin{equation}
D(0)=M\!\int d^3r\,r^2p(r)=-\frac{4M}{15}\!\int d^3r\,r^2s(r),
\end{equation}
\begin{equation}
\int d^3r\,p(r)=0,
\end{equation}
\begin{equation}
\langle r^2\rangle_{\rm mass}=6A'(0)-\frac{3D(0)}{2M^2}=\frac{\int d^3r\,r^2\varepsilon(r)}{M},
\end{equation}
\begin{equation}
\langle r^2\rangle_{\rm scalar}=\langle r^2\rangle_{\rm mass}-\frac{3D(0)}{M^2}.
\end{equation}
In $D(0)$, $M$ is the energy before the center-of-mass correction, $E=3\hbar\omega+E_{\rm field}=\qty{1615}{\uMeV}$; with the corrected mass, \qty{1458}{\uMeV}, $D(0)$ would be $-1.07$. These are the mass and scalar radii of J/$\psi$-007, so the comparison is definition for definition, except that J/$\psi$-007 measures the gluonic parts $A_g$, $D_g$ and the model gives the total, and the static limit neglects recoil corrections of order $1/(MR)^2$.

The von Laue condition and the equality of the two expressions for $D(0)$ are not imposed: they follow from the field equations and check the numerics. The pressure is repulsive in the core and binding outside, as in the DVCS result, with a weak outer lobe beyond \qty{1.23}{\ufm} (Fig.~\ref{fig:nucleon}).

\begin{figure*}[t]
\centering
\includegraphics[width=0.5\textwidth]{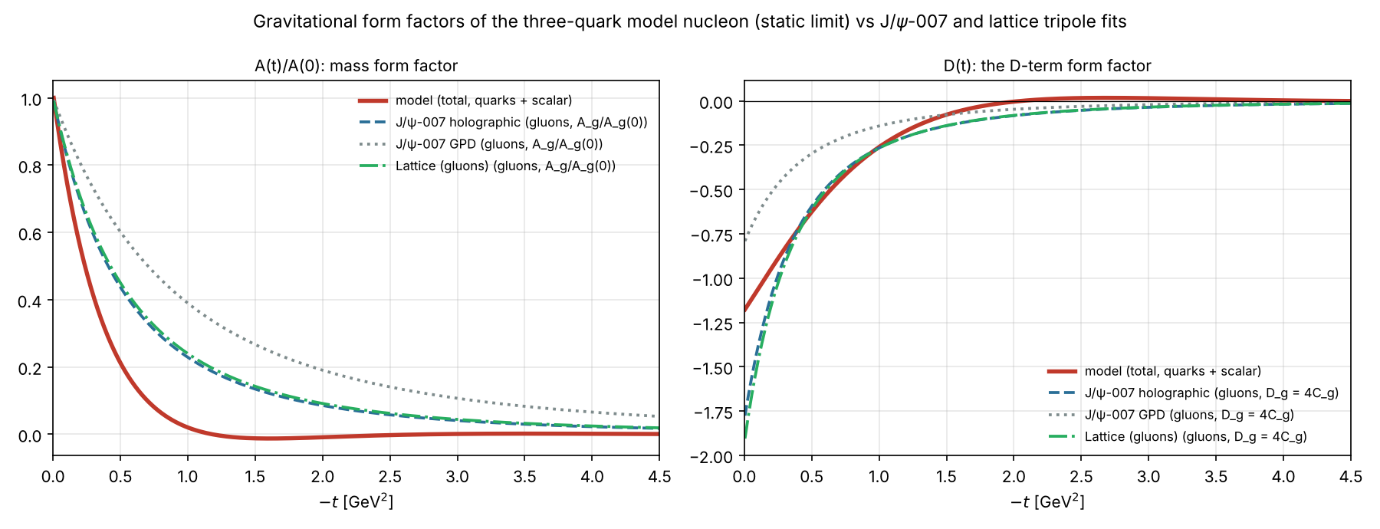}
\caption{Gravitational form factors $A(t)/A(0)$ (left) and $D(t)$ (right): the model (red) against the J/$\psi$-007 fits and lattice QCD.}\label{fig:ff}
\end{figure*}

\paragraph{The model's form factors.} Figure~\ref{fig:ff} shows $A(t)$ and $D(t)$ of the three-quark solution of Sec.~\ref{sec:results} over the J/$\psi$-007 range, $0<-t<\qty{4.5}{\uGeV^2}$, against the tripole fits of J/$\psi$-007 and lattice QCD. $A(t)$ follows from the energy density, taking $B(t)=0$ ($J=A/2$), which holds exactly at $t=0$ and approximately in soliton models.

\paragraph{$D(t)$ agrees closely at intermediate $-t$.} The model follows the holographic and lattice curves to within 7\% from 0.3 to \qty{1.0}{\uGeV^2}. At $t=0$ it is smaller in magnitude ($-1.18$ against the gluonic $-1.8$ and $-1.9$, and the lattice total $-3.35\pm0.58$ of Hackett \textit{et al.}~\cite{Hackett24}), and beyond about \qty{1.2}{\uGeV^2} it falls off faster than the data. $A(t)$, by contrast, falls much too fast, 0.2 against 0.44 at $-t=\qty{0.5}{\uGeV^2}$ and essentially zero beyond \qty{1}{\uGeV^2}: the data follow a power law, the signature of point-like constituents, while the model's smooth mean-field distributions fall roughly exponentially.

%% ====================================================================
\section{Discussion and outlook}\label{sec:discussion}

Table~\ref{tab:discrepancies} (Sec.~\ref{sec:discrepancies}) collects the model's weak points; two need comment here.

\begin{itemize}
\item \textbf{The mass.} The model gives \qty{1.46}{\uGeV} against the spin-averaged \qty{1085}{\uMeV}, as the bare MIT bag does. The pion cloud is the main missing correction; the self-consistent solution of Sec.~\ref{sec:pion} lowers the mass to \qty{1280}{\uMeV}. With the SU(6) factor $5/3$ the profile gives $g_A=1.27$ (measured 1.275; bare MIT bag about 1.09), a check of the profile rather than a prediction.

\item \textbf{The shape of $V(\phi)$.} Potentials with a second, bag-like minimum ($V=m_\phi^2s^2(1-\eta s^2)/(2\beta)$, $s=1-1/\phi$, $\eta$ up to 0.9) gave masses 0.4--6\% higher than the quadratic case: the bag forms through the quark source alone. Such a term resembles the Friedberg--Lee and chromodielectric models~\cite{Nielsen82,Pirner92}, but cannot stand in for the pion cloud: $\phi$ is an isosinglet whose reach outside a hadron is fixed by $m_\phi\approx\qty{2}{\uGeV}$ (\qty{0.1}{\ufm}).

\end{itemize}

%% --------------------------------------------------------------------
\subsection{Discrepancies with experiment}\label{sec:discrepancies}

Table~\ref{tab:discrepancies} lists where the model and the data disagree. Most entries trace back to three simplifications: the mean-field treatment of the quarks, the comparison of total form factors with measured quark or gluon parts, and the static limit.

\begin{table*}[t]
\caption{Discrepancies between the model and experiment or lattice QCD: where they appear, their probable cause and possible remedies.}\label{tab:discrepancies}
\begin{ruledtabular}
\footnotesize
\begin{tabular}{>{\raggedright\arraybackslash}p{0.22\textwidth}>{\raggedright\arraybackslash}p{0.38\textwidth}>{\raggedright\arraybackslash}p{0.33\textwidth}}
Quantity (model vs data) & Probable cause & How to address it\\
\hline
Mass (\qty{1458}{\uMeV}, \qty{1280}{\uMeV} with pions, vs \qty{1085}{\uMeV} spin-averaged, \qty{938}{\uMeV} for $N$) & Hedgehog not projected onto $N$ and $\Delta$; zero-point energy and spin-dependent forces missing & Spin--isospin projection; zero-point energy; stronger coupling\\
$N$--$\Delta$ splitting (0 vs \qty{293}{\uMeV}) & The scalar is spin-blind & Add a spin-dependent interaction; the pion cloud gives roughly \qty{70}{\uMeV}\\
Mass and scalar radii (Table~\ref{tab:props}) & The model gives the total $T^{\mu\nu}$, the data the gluonic part; the two extractions differ widely & Split $T^{\mu\nu}$ into quark and scalar parts\\
$D(0)$ ($-1.18$, $-2.25$ with pions, vs lattice total $-3.35\pm0.58$) & Without pions $D(0)$ is too small; pions bring it to two-thirds of the lattice total, as in the chiral quark-soliton model~\cite{Goeke07} & Split $D$ into quark, scalar and pion parts; project the hedgehog\\
$A(t)$ (0.21 vs 0.44 at $-t=\qty{0.5}{\uGeV^2}$) & Smooth mean-field densities fall exponentially; the data fall as a power law (point-like constituents) & Go beyond mean field; add short-distance structure; compute $B(t)$\\
Spin (all of $J=\tfrac12$ from quarks vs about half from gluons) & The static scalar carries no angular momentum & Add a field that can carry angular momentum\\
$2S$ level of muonic hydrogen ($\approx\qty{-0.72}{\ueV}$ vs a proton-size effect of about \qty{4}{\umeV}) & The scalar couples universally, so the lepton's mass also falls inside the proton & Couple $\phi$ to quarks only, or screen leptons\\
\end{tabular}
\end{ruledtabular}
\end{table*}

\paragraph{Further work.} Besides these remedies, the model needs convergence beyond $\beta\ell_P^2=40$. Magnetic moments, $G_E(Q^2)$ and above all the mass quadrupole would test it further: a tensor interaction would predict mass quadrupoles of the $\Delta$ and of the $N\to\Delta$ transition~\cite{KimSun21,Buchmann01,Miller03}, whose ratio to the charge quadrupoles is a distinctive test.

%% --------------------------------------------------------------------
\subsection{The pion cloud: a self-consistent chiral solution}\label{sec:pion}

The scalar gives the quarks a mass and so breaks chiral symmetry outright; the model therefore has no pion. We add one as in chiral bag and chiral soliton models. The quark mass term becomes $(m/\sqrt\phi)\,\bar\psi(\cos\theta+i\gamma_5\boldsymbol\tau\cdot\hat{\mathbf r}\sin\theta)\psi$, with the pion field in hedgehog form, $\boldsymbol\pi=f_\pi\,\theta(\rt)\,\hat{\mathbf r}$, and the Lagrangian of the nonlinear $\sigma$-model ($f_\pi=\qty{92.4}{\uMeV}$, $m_\pi=\qty{138}{\uMeV}$). The pion is added by hand; it does not come from the geometry. With the three quarks in the grand-spin-zero orbital, the reduced system of Sec.~\ref{sec:limit} acquires the chiral terms $M\cos\theta$ and $M\sin\theta$ ($M=e^{-u/2}$) in the Dirac equations, the quark source of $u$ becomes $-6\beta\ell_P^2M[(f^2-g^2)\cos\theta+2fg\sin\theta]$, and $\theta$ obeys $\theta''+2\theta'/\rt-\sin2\theta/\rt^2-m_\pi^2\sin\theta=\frac{3M}{4\pi f_\pi^2}[2fg\cos\theta-(f^2-g^2)\sin\theta]$; at $\theta=0$ we recover Eqs.~(\ref{eq:red1})--(\ref{eq:red3}). The pion field adds the energy $E_\pi=4\pi\!\int\rt^2[\frac{f_\pi^2}{2}(\theta'^2+2\sin^2\theta/\rt^2)+f_\pi^2m_\pi^2(1-\cos\theta)]\,d\rt$ to $E=3\hbar\omega+E_{\rm field}$. The equations are solved together as in Sec.~\ref{sec:numerics}, at the same coupling and $m_\phi/m$. Because $f_\pi$ and $m_\pi$ are fixed in MeV, the unit $\hbar/(mc)$ is iterated until the charge radius is again \qty{0.84}{\ufm}; this gives $m=\qty{662}{\uMeV}$.

\paragraph{Results.} The pion cloud lowers the mass from 1458 to \qty{1280}{\uMeV} (\qty{1448}{\uMeV} before the c.m.\ correction). The pion field carries \qty{101}{\uMeV}; $|\theta|$ peaks at \qty{0.32}{rad} near \qty{0.8}{\ufm}, at the bag wall, and reaches out to about \qty{2}{\ufm}. The geometry changes little: $\phi(0)$ falls from 158 to 140, the inner quark mass stays at \qty{56}{\uMeV}, and the outer mass falls from 699 to \qty{662}{\uMeV}.

\paragraph{$D$-term and pressure.} With the pion field's stress tensor included, the von Laue condition still holds (to $10^{-8}$). The pion cloud makes $D(0)$ almost twice as negative, $-2.25$ against $-1.18$ ($M=E$, as in Sec.~\ref{sec:gff}; $-1.99$ with the c.m.-corrected mass), about two-thirds of the lattice total $-3.35\pm0.58$~\cite{Hackett24}; $-1.40$ of it comes from the pion field, while the quark and scalar parts shrink from $+0.85$ and $-2.03$ to $+0.49$ and $-1.34$. The pressure keeps its pattern: its sign change moves from 0.72 to \qty{0.74}{\ufm} and its central value falls from 1.4 to $\qty{1.0e34}{\uPa}$. Because the pion contribution is long-ranged, $D(t)$ steepens at small $-t$, falling below the gluonic fit at intermediate $-t$ ($-0.43$ against $-0.60$ at \qty{0.5}{\uGeV^2}).

\paragraph{Limits.} The hedgehog mixes $N$ and $\Delta$, so its energy approximates the spin-averaged \qty{1085}{\uMeV}. The radii and $A(t)$ have not been recomputed with the pion cloud.

%% --------------------------------------------------------------------
\subsection{A test of universality: muonic hydrogen}\label{sec:muonic}

The scalar couples to the trace of the stress--energy tensor of all matter, so a lepton inside the nucleon also has the mass $m_\ell/\sqrt\phi$. This can be tested where a lepton overlaps the proton, in the $S$ states of hydrogen-like atoms. The lepton's wave function is constant across the proton, so to first order the level shifts by
\begin{equation}
\Delta E\approx-m_\ell c^2\,|\psi(0)|^2\int\big(1-\phi^{-1/2}\big)\,d^3r .
\end{equation}
For the solution of Sec.~\ref{sec:results} ($\phi=158$ at the centre, 9.5 at \qty{0.8}{\ufm}, 2.8 at \qty{1}{\ufm} and 1.14 at \qty{1.3}{\ufm}) the integral, evaluated on the numerical solution, is \qty{3.95}{\ufm^3}. In muonic hydrogen $|\psi_{2S}(0)|^2=1/(8\pi a^3)$ with $a=\qty{285}{\ufm}$, which gives $\Delta E(2S)\approx\qty{-0.72}{\ueV}$, while the $2P$ level is unaffected. The measured $2S$--$2P$ splitting is \qty{0.202}{\ueV}, of which the whole proton-size effect is about \qty{4}{\umeV}, and it is accounted for by QED to well below \qty{1}{\umeV}~\cite{Pohl10,Antognini13}.

The estimate is first order and neglects the lepton's back-reaction on $\phi$, but neither can close a gap of several hundred, so the universal coupling is excluded. The alternatives are to couple $\phi$ to quarks only, which gives up the universality that makes the scalar part of gravity, or to find a mechanism that screens $\phi$ from leptons. We have none; this is the most serious open problem of the model.

%% ====================================================================
\section{Conclusions}\label{sec:conclusions}

We have explored a gravostrong interaction as a possible description of nucleon structure: the tensor field of general relativity together with a massive Brans--Dicke scalar ($m_\phi c^2\approx\qty{2}{\uGeV}$) that, as $\omega_{\BD}\to-3/2$, is strongly coupled to the trace of the quarks' stress--energy tensor. A single action then describes the binding of quarks inside a hadron and ordinary gravity outside it.

\paragraph{What the model reproduces.} A self-consistent, mechanically stable three-quark nucleon forms with a bag that is not put in by hand: the quark mass falls from \qty{699}{\uMeV} outside to \qty{56}{\uMeV} inside, across a smooth wall near \qty{1}{\ufm}. The confining force vanishes near the centre and peaks at \qty{1.1}{\uGeV\per\ufm}, close to the QCD string tension, although a quark escapes with about \qty{280}{\uMeV}. The pressure is repulsive in the core and binding outside, with $D(0)=-1.18$ ($-2.25$ with the pion cloud, against a lattice total of $-3.35\pm0.58$); with the pion cloud the mass falls to \qty{1.28}{\uGeV} and $g_A=1.27$ with the SU(6) factor.

\paragraph{What it does not yet achieve.} Table~\ref{tab:discrepancies} lists where the model still disagrees with experiment; the most serious entry is the muonic-hydrogen shift of Sec.~\ref{sec:muonic}, which excludes a universal coupling. The model also has no color dynamics, the pion is added by hand, the scalar is flavor-blind so the proton and neutron are degenerate, and nucleon--nucleon forces and loop corrections have not been studied.

The results are exploratory. On this evidence a geometric scalar--tensor interaction can produce a bag-like nucleon whose structure has the same pattern as in QCD. Whether the gravostrong picture is more than a geometric reformulation of soliton bag models will be decided by the tests in Table~\ref{tab:discrepancies}, above all the universality of the coupling and the separation of the nucleon from the $\Delta$.

%% ====================================================================
\appendix
\section{Geometry of the bag}\label{sec:geometry}

In the Jordan frame, the metric the quarks feel, the interior of the solution of Sec.~\ref{sec:results} is strongly curved. The Ricci scalar of $ds^2=\phi^{-1}(-c^2dt^2+d\rt^2+\rt^2d\Omega^2)$, with $u=\ln\phi$, is $R=3\phi(u''+2u'/\rt-u'^2/2)$. It is about $-1.2\times10^4\,\mathrm{fm}^{-2}$ at the centre, changes sign near \qty{1.06}{\ufm} and vanishes beyond \qty{2}{\ufm}; $Rr^2$ is largest, about $-75$, near the charge radius. The areal radius at $\rt=\qty{0.84}{\ufm}$ is only \qty{0.31}{\ufm}. No horizon forms, since $\alpha>0$ everywhere; a lapse that changed sign is excluded anyway, since static, regular Dirac matter cannot sit outside a surface where $g_{tt}=0$~\cite{Finster99}.

The curvature acts on the quarks only through their mass: the massless Dirac equation is conformally invariant, so in the Einstein frame a quark moves in flat space with mass $m\phi^{-1/2}$, \qty{56}{\uMeV} at the centre, about \qty{100}{\uMeV} at \qty{0.5}{\ufm} and \qty{699}{\uMeV} outside. This is the bag-model picture with a smooth wall, and in this sense the interior mimics asymptotic freedom.

%% ====================================================================
\bibliography{refs}

\end{document}